\documentclass[twocolumn]{aastex702}
\usepackage{amsmath,amssymb,bm}
\usepackage{graphicx}
\usepackage{xcolor}
\usepackage{booktabs}
\usepackage{tabularx}
\usepackage{array}
\usepackage{ragged2e}
\usepackage{makecell}

\graphicspath{{./}{figures/}}

\newcommand{\hb}[1]{\hat{\bm{#1}}}
\newcolumntype{L}[1]{>{\RaggedRight\arraybackslash}p{#1}}

\begin{document}

\title{Striking similarity of the helical transition layer of interplanetary quasi-parallel shocks}

\correspondingauthor{Michal Golan}

\author{Michal Golan}
\affiliation{Ben-Gurion University of the Negev,
Beer-Sheva, Israel}
\email{golanmic@post.bgu.ac.il}

\author{Michael Gedalin}
\affiliation{Ben-Gurion University of the Negev,
Beer-Sheva, Israel}
\email{gedalin@bgu.ac.il}

\begin{abstract}
Collisionless shocks are ubiquitous in space plasmas. Magnetized shocks are characterized by the magnetic profile of the transition region. It is widely believed that quasi-parallel shock transitions are amorphous without specific common features, in contrast with quasi-perpendicular shocks always having a sharp magnetic ramp. Here, we show that the transition regions of interplanetary quasi-parallel shocks consist of several rotations of a large tangential magnetic field confined within a narrow region. This helical structure emerges as a common feature of quasi-parallel shocks, replacing the ramp of quasi-perpendicular shocks.
\end{abstract}


\section{Introduction}\label{sec:intro}

 Collisionless shocks are one of the most ubiquitous phenomena in space plasmas. Magnetized shocks play a fundamental role in the conversion of bulk-flow energy into thermal energy of particles, magnetic field enhancement, and acceleration of charged particles to high energies~\citep{Treumann2009Fundamentals-of}. A shock is a multi-scale system. The heating and magnetic enhancement occur within a narrow shock transition, while the acceleration requires interaction with turbulence at much larger scales~\citep{Drury1983An-introduction}. While the macroscopic jump conditions, that is, the relation between the upstream and downstream parameters (Rankine-Hugoniot relations), are well established~\citep{Kennel1985A-quarter-centu}, the internal structure of the shock transition remains an active area of research. Shocks are categorized by the angle \(\theta_{Bn}\) between the shock normal and the upstream magnetic field. The structure of a quasi-perpendicular, \(
\theta_{Bn}>45^\circ\), shock  
transition differs from that for a quasi-parallel one \(
\theta_{Bn}<45^\circ\)~\cite{Bale2005Quasi-perpendic,Burgess2005Quasi-parallel-,Burgess2013Microphysics-of,Krasnoselskikh2013The-Dynamic-Qua}.
 Quasi-perpendicular shocks have a clearly ordered transition structure~\citep{Scudder1986The-resolved-la3,Bale2005Quasi-perpendic}.  A "typical" supercritical shock has a foot with a gradual, moderate increase of the magnetic field, produced by reflected-gyrating ions, and overshoot and downstream oscillations due to the gyration of the ions crossing the shock~\citep{Gedalin2026Rev.Geophys.CollisionlessShocksContemporary}.   The main magnetic field increase occurs at a narrow ramp~\citep{Newbury1998The-ramp-widths,Hobara2010Statistical-stu,Krasnoselskikh2013The-Dynamic-Qua}. In contrast, quasi-parallel shocks are commonly regarded as possessing a broader and more irregular structure \citep{Schwartz1991Quasi-parallel-,Burgess2005Quasi-parallel-}, produced by merging of intense upstream fluctuations, generated in the extended foreshock by reflected-backstreaming particles and swept toward the shock by the flow~\citep{Scholer1993Upstream-waves-,Greenstadt1982Large-amplitude}.  Consequently, the magnetic field in the transition region of quasi-parallel shocks is widely believed to be fundamentally different from that of quasi-perpendicular shocks, being not ordered and even being a random ensemble of large-amplitude magnetic fluctuations~\citep{Krasnoselskikh2013The-Dynamic-Qua,Burgess2013Microphysics-of}. Observations of two heliospheric shocks in quite different environments have revealed that a quasi-parallel shock can exist without a foreshock filled with large-amplitude waves, so that the scenario of merging structures forming a shock front is not universal~\citep{Balikhin2023Structure-of-a-,Jebaraj2024Acceleration-of}. Recent high-resolution observations suggest that the transition region of quasi-parallel shocks may not be as unordered as is it commonly believed. Analysis of the magnetic-field evolution through a large number of quasi-parallel shocks reveals a systematic rotational behavior  of the magnetic field vector across the transition region. Rather than exhibiting a completely random evolution, the magnetic field vector follows a coherent trajectory, indicating the existence of an underlying ordered structure within the shock transition.  The existence of such organization is of considerable importance. Theoretical treatment of quasi-perpendicular collisionless shock transitions, either analytical or numerical test particle tracing, relies on the assumption that the macroscopic magnetic field is well-ordered~\citep{Gedalin2026Rev.Geophys.CollisionlessShocksContemporary}. Such approaches become increasingly difficult to justify if the transition is extended and chaotic. Evidence for an ordered rotational structure therefore opens the way for using the existing theoretical methods for description and explanation of the magnetic field behavior in the quasi-parallel shock transition. Evolution of the ion distributions across the shock, including their reflection, acceleration, and thermalization,  strongly depends on the macroscopic fields inside the shock front, that is, on the structure of the shock transition. The moments of the ion distribution function vary accordingly. Since the governing plasma equations depend directly on these moments, substantial modifications of the effective shock dynamics are expected throughout the transition. Understanding the relationship between magnetic-field rotation, particle evolution, and local dissipation is therefore essential for developing a self-consistent description of the ramp structure.

In this work, we investigate the magnetic-field evolution within quasi-parallel shock ramps using high-resolution spacecraft observations. We demonstrate the presence of a coherent rotational pattern across the transition and examine its implications for analytical models of shock structure. The results suggest that the quasi-parallel shock ramp may possess a significantly greater degree of organization than previously recognized, providing new constraints on theoretical descriptions of collisionless shock dissipation.

\section{Observations}

\subsection{Magnetic rotations across quasi-parallel shocks}
\begin{figure*}[htb]
    \centering
    \includegraphics[width=0.75\textwidth]{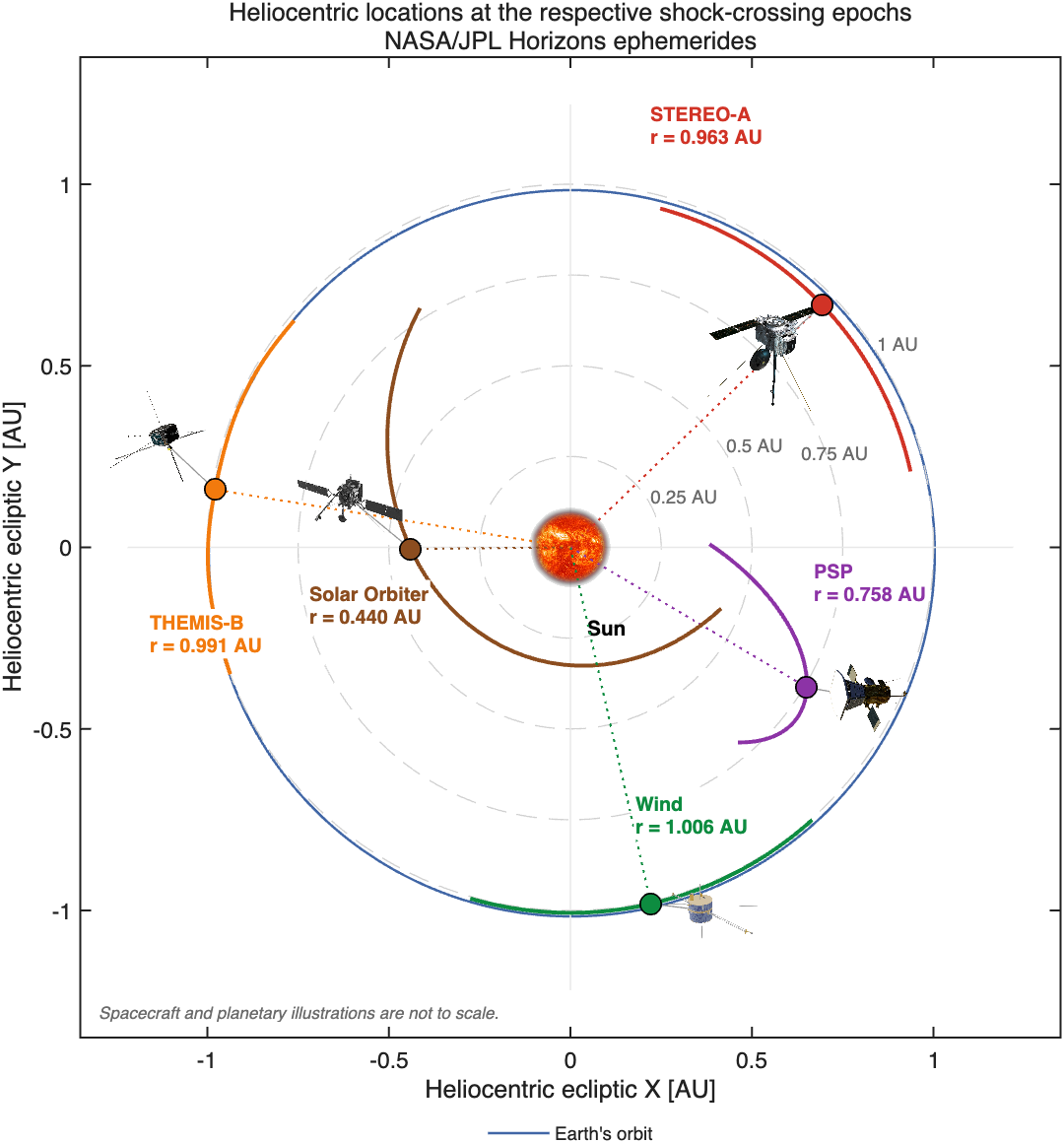}
    \caption{
Heliocentric spacecraft locations at the epochs of the analyzed shock
crossings. Parker Solar Probe (PSP), Solar Orbiter, STEREO-A, Wind, and
THEMIS-B/ARTEMIS-P1 are shown projected onto the J2000 ecliptic plane.
Each spacecraft is plotted at its respective shock-crossing epoch;
the positions therefore do not represent a simultaneous heliospheric
configuration. Colored curves show spacecraft trajectory segments
around each event, and dotted lines connect the Sun to the corresponding
event positions. The blue curve shows Earth's orbit for spatial context.
Labels give the three-dimensional heliocentric distances in astronomical
units (AU). Spacecraft and Sun images are illustrative and are not to
scale. Positions and trajectories are calculated from NASA/JPL Horizons
ephemerides.
    }
    \label{fig:spacecraft_locations}
\end{figure*}

We analyze a set of interplanetary collisionless shocks observed  by various spacecraft at various locations  in the inner heliosphere, within 1 AU. All selected events are characterized by quasi-parallel geometries, with shock angles in the range $\theta_{Bn} \approx 7^\circ$--$46^\circ$, and moderate Mach numbers ($M_A \lesssim 10$). 
Figure~\ref{fig:spacecraft_locations} places the analyzed events in their
heliospheric context, showing the spacecraft locations at the respective
shock-crossing epochs. Positions and trajectories are obtained from
NASA/JPL Horizons ephemerides \citep{Giorgini1996}.
 The corresponding shock parameters used in the analysis are summarized in Table~\ref{table:params}.

Several coplanarity methods were evaluated for the shock-normal determination~\citep{Schwartz1998Shock-and-Disco}.
All examined events exhibit a clearly identifiable rotational structure of the tangential magnetic field through the shock transition. The rotation is observed as a coherent and continuous evolution of the magnetic-field vector across the transition region, indicating a level of organization that is not currently expected to be commonly associated with quasi-parallel shock dynamics.

\subsection{PSP 2021-06-30 14:58:19 event}
\begin{figure*}[t]
\centering
\includegraphics[width=\textwidth]{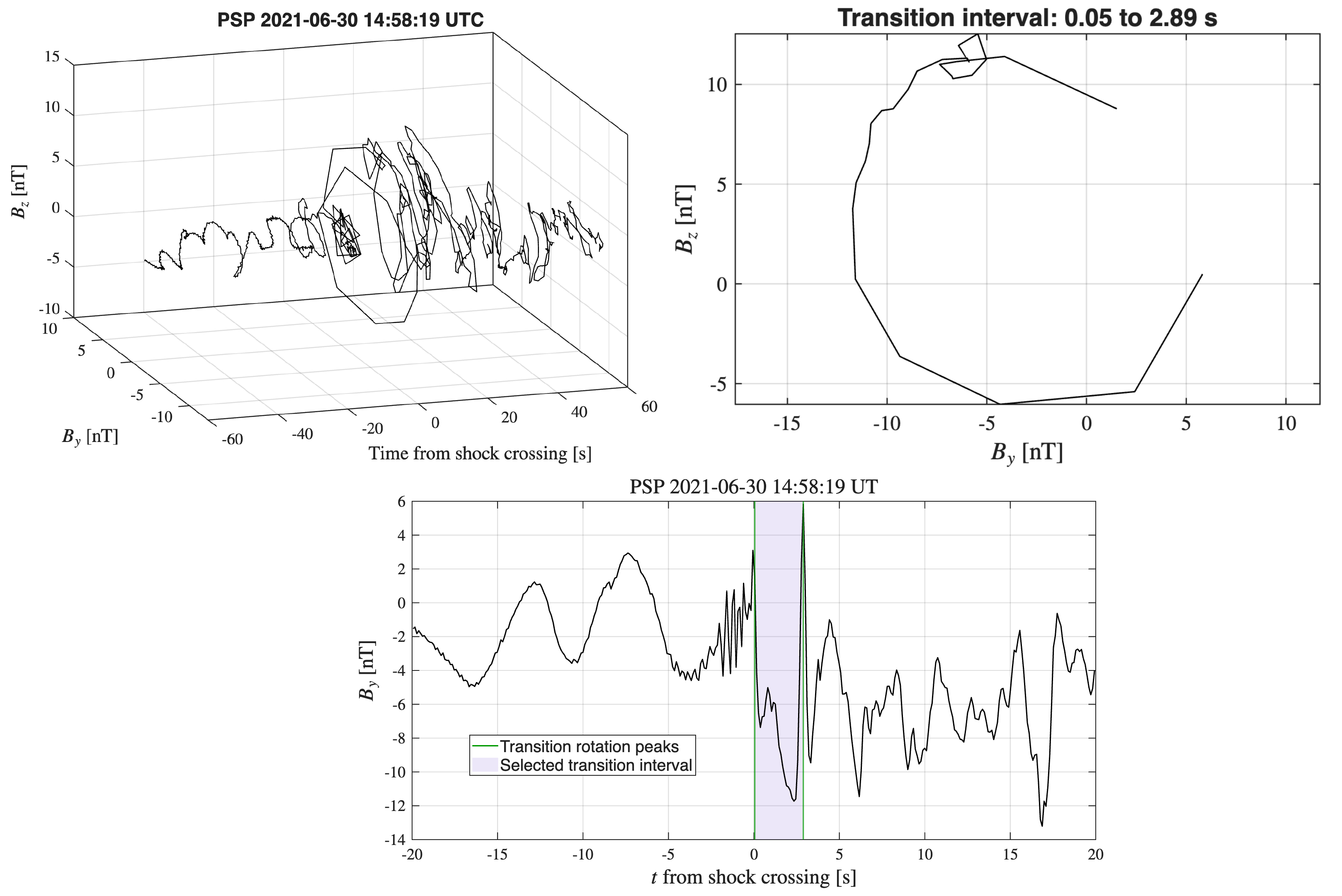}
\caption{
PSP observation of the 2021 June 30 interplanetary shock.
Top left panel: the evolution of the tangential magnetic field through the shock transition in the shock coordinates (see text). The magnetic field rotation is visible across the transition. Top right panel: the corresponding hodogram of the rotating tangential magnetic field in the region of strong rotating field. Bottom panel: the tangential magnetic-field component $B_y$ as a function of time relative
to the PSP shock crossing. The green vertical lines indicate the two selected points marking one complete magnetic-field rotation within the shock transition. The time interval between these points represents the measured duration of the rotation. The shaded region indicates the selected shock-transition interval.}
\label{fig:psp}
\end{figure*}

The interplanetary shock was observed by Parker Solar Probe (PSP) on
2021 June 30 at 14:58:19 UT. Magnetic-field measurements were obtained from the FIELDS
instrument suite~\citep{Bale2016FIELDS}, while proton plasma
measurements were obtained from the Solar Probe Cup (SPC),
part of the SWEAP investigation~\citep{Kasper2016SWEAP,Case2020SPC}.
 For this shock crossing the L2 level (calibrated, science-ready), the magnetic field is available at a resolution of 10 samples per second. Vector quantities are given in the inertial radial–tangential–normal (RTN) coordinates.  
 The upstream and downstream intervals for calculating the mean upstream and downstream magnetic fields were chosen visually as
 $-194.4<t< -95.5$ s and $77.3<t<271.8$ s relative to the shock crossing,
respectively.

Within the selected shock-transition interval, one complete magnetic-field rotation is identified between two successive same-phase points, as shown in Figure~\ref{fig:psp}. The duration of the rotation is determined from the plot of \(B_y(t)\) in the bottom panel of Figure~\ref{fig:psp} as a peak-to-peak time difference.
The measured rotation takes approximately $2.8$ s,
corresponding to a spatial separation of $\approx 381$ km,
or $5.75\,d_i$ , or \(\approx 1.4 r_u\).

\subsection{Solar Orbiter 2022-03-11 19:52:20 event}

\begin{figure*}[t]
\centering
\includegraphics[width=\textwidth]{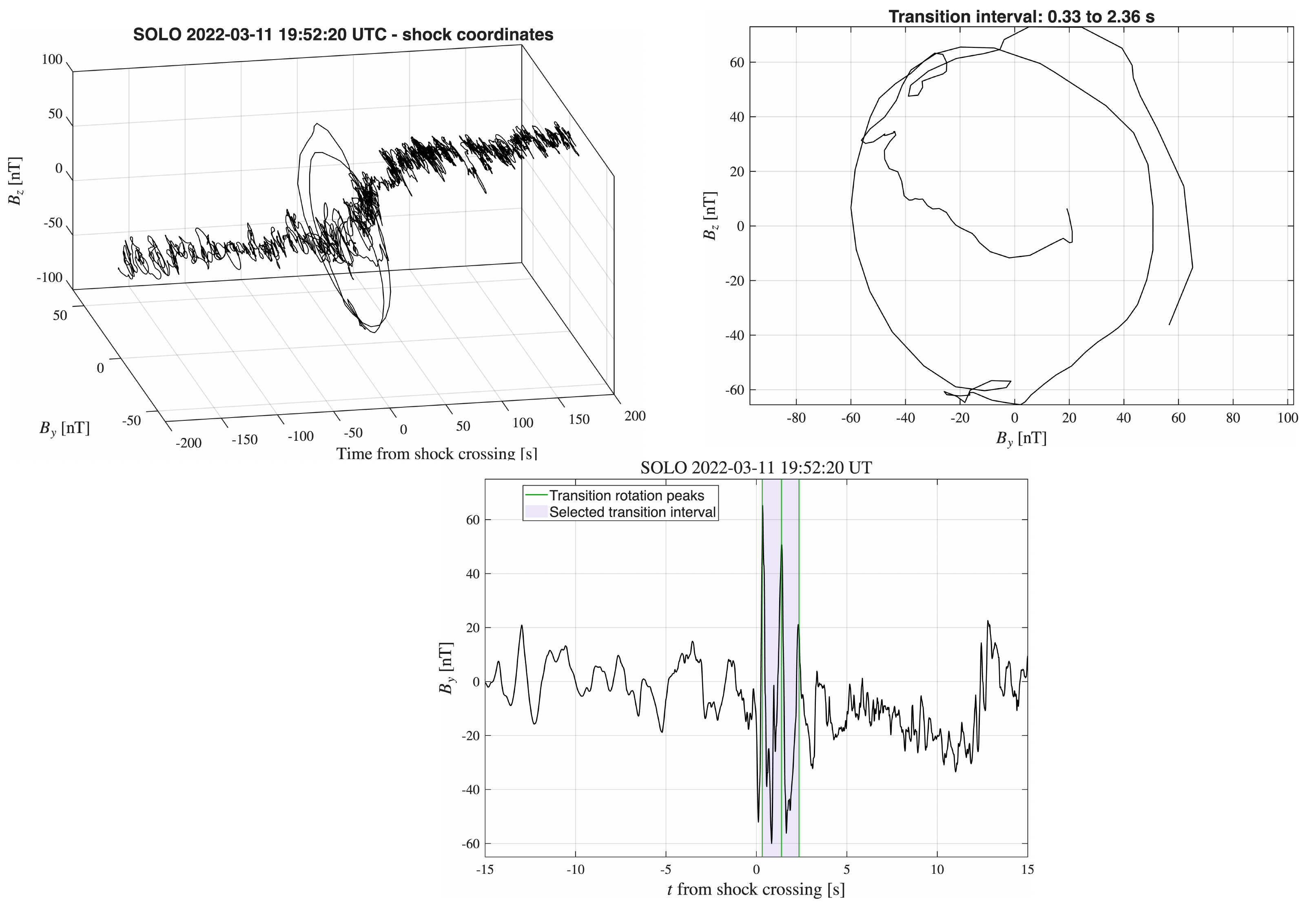}
\caption{
Solar Orbiter observation of the 2022 March 11 interplanetary shock.
Top left panel: the evolution of the tangential magnetic field through the shock transition in the shock coordinates (see text). The magnetic field rotation is visible across the transition. Top right panel: the corresponding hodogram of the rotating tangential magnetic field in the region of strong rotating field. Bottom panel: the tangential magnetic-field component $B_y$ as a function of time relative
to the Solar Orbiter shock crossing. The green vertical lines indicate the
three selected points marking two complete magnetic-field rotations within
the shock transition. The time intervals between consecutive selected points
represent the measured durations of the rotations. The shaded region indicates
the selected shock-transition interval.
}
\label{fig:solo}
\end{figure*}

The interplanetary shock was observed by Solar Orbiter (SOLO) on
2022 March 11 at 19:52:20 UT.
Magnetic-field measurements were obtained from the Solar Orbiter
Magnetometer (MAG)~\citep{Horbury2020MAG}, while proton plasma
measurements were obtained from the Proton and Alpha Sensor (PAS),
part of the Solar Wind Analyser (SWA) suite~\citep{Owen2020SWA}.
At the time of the shock crossing, Solar Orbiter was located in the inner
heliosphere at a heliocentric distance of approximately $0.44$ AU.
For this shock crossing, the MAG burst measurements have a sampling rate
of $64$ samples per second.
Vector quantities are given in the inertial
radial--tangential--normal (RTN) coordinates.
The upstream and downstream intervals for calculating the mean
upstream and downstream magnetic fields were chosen visually as
$-40.0<t<-2.3$ s and $52.7<t<148.0$ s relative to the shock crossing,
respectively.

Within the selected shock-transition interval, two complete magnetic-field rotations are identified, as shown in Figure~\ref{fig:solo}. The duration of each rotation is determined from the plot of $B_y(t)$ in the bottom panel of Figure~\ref{fig:solo} as a peak-to-peak time difference.

The two rotations have a total duration of approximately $2.0$ s. The individual rotation periods are approximately $1.1$ s and $0.9$ s, corresponding to spatial separations
of $354$ km and $303$ km, or
$10.16\,d_i$ and $8.69\,d_i$, respectively.
The mean rotation period is approximately
$1.0$ s, corresponding to a mean spatial separation
of $329$ km, or $9.43\,d_i$, or \(\approx 3.3 r_u\).
The full selected transition width is approximately
$657$ km, or $18.86\,d_i$.

\subsection{WIND 2021-07-05 00:35:40 event}

\begin{figure*}[t]
\centering
\includegraphics[width=\textwidth]{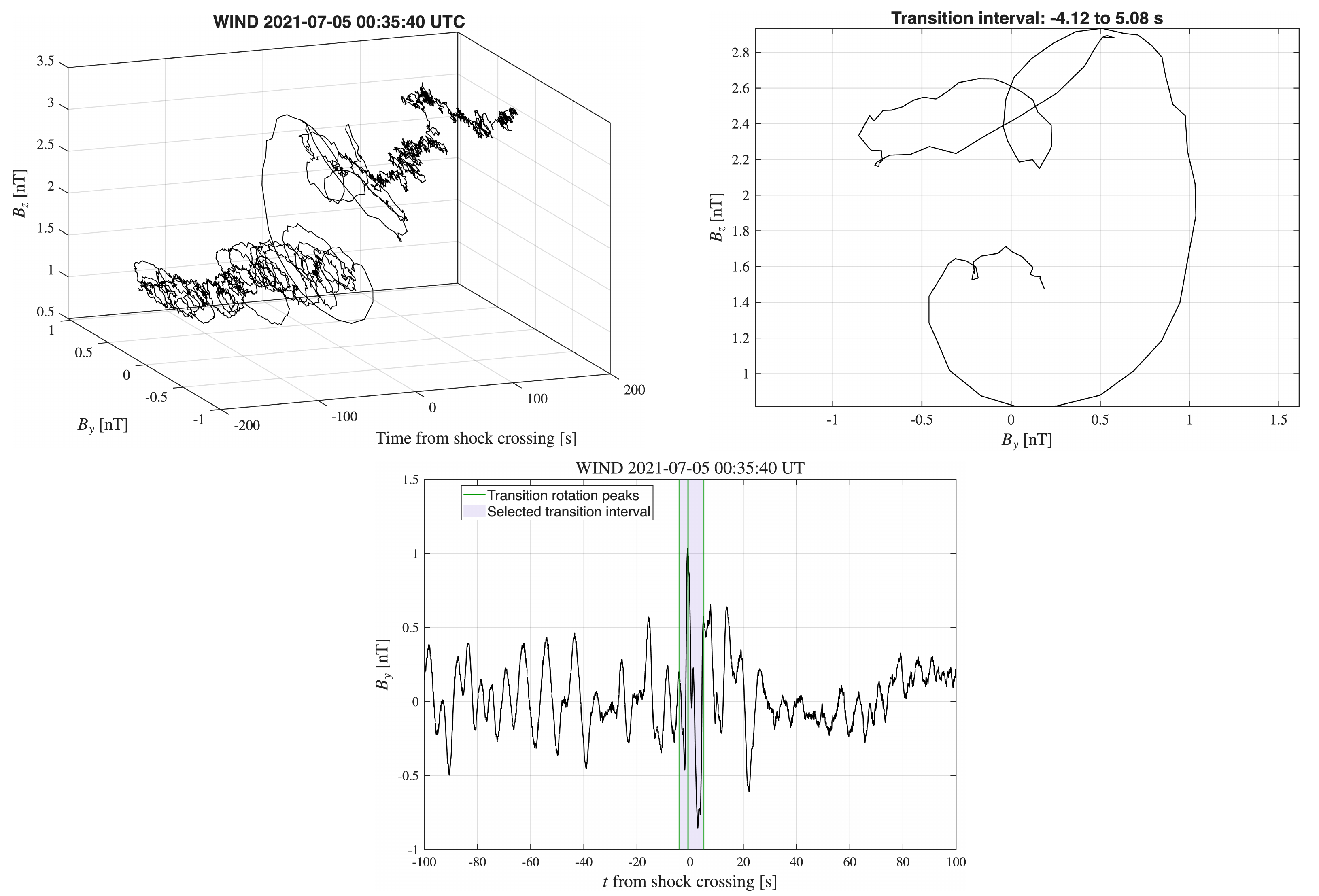}
\caption{
WIND observation of the 2021 July 5 interplanetary shock.
Top left panel: the evolution of the tangential magnetic field through the shock
transition in the shock coordinates (see text). The magnetic field rotation is
visible across the transition. Top right panel: the corresponding hodogram of the
rotating tangential magnetic field in the region of strong rotating field. Bottom panel: the tangential magnetic-field component $B_y$ as a function of time relative
to the WIND shock crossing. The green vertical lines indicate the three
selected points marking two complete magnetic-field rotations within the shock
transition. The time intervals between consecutive selected points represent
the measured durations of the rotations. The shaded region indicates the
selected shock-transition interval. }
\label{fig:wind}
\end{figure*}

The interplanetary shock was observed by Wind on
2021 July 5 at 00:35:40 UT.
Magnetic-field measurements were obtained from the Magnetic Field
Investigation (MFI) \citep{Lepping1995MFI}, while proton plasma
measurements were obtained from the Solar Wind Experiment (SWE)
\citep{Ogilvie1995SWE}.
At the time of the shock crossing, Wind was located near the Sun--Earth
$L_1$ Lagrange point \citep{NASAWindMission}, upstream of the terrestrial magnetosphere.
For this shock crossing, the high-resolution magnetic field is available
at a resolution of $10$ samples per second.
Vector quantities are given in the inertial radial--tangential--normal
(RTN) coordinates.
The upstream and downstream intervals for calculating the mean upstream
and downstream magnetic fields were chosen visually as
$-81.5<t<-26.9$ s and $30.6<t<95.1$ s relative to the shock crossing,
respectively.

Within the selected shock-transition interval,
two complete magnetic-field rotations are identified
between three selected points in Figure~\ref{fig:wind}, bottom panel.
The two measured rotations take approximately
$3.2$ s and $8.7$ s,
corresponding to spatial separations of
$189$ km and $508$ km,
or $1.76\,d_i$ and $4.74\,d_i$, respectively.
The mean rotation duration is approximately
$5.9$ s, corresponding to a mean spatial separation of
$348$ km, or $3.25\,d_i$, or \(\approx 1.2 r_u\).

\subsection{STEREO-A 2007-10-18 16:46:12 event}

\begin{figure*}[t]
\centering
\includegraphics[width=\textwidth]{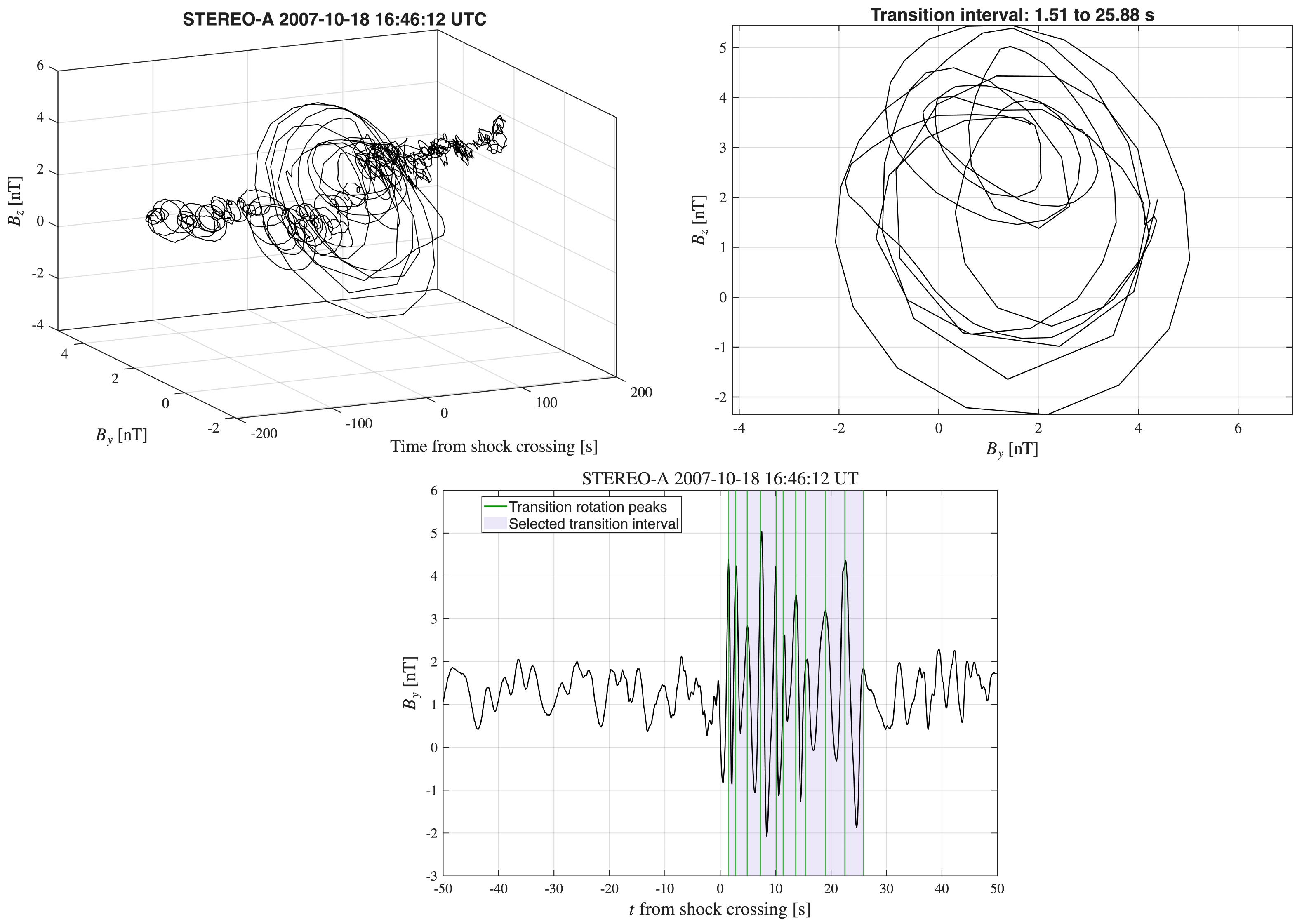}
\caption{
STEREO-A observation of the 2007 October 18 interplanetary shock.
Top left panel: the evolution of the tangential magnetic field through the shock
transition in the shock coordinates (see text). The magnetic field rotation
is visible across the transition. Top right panel: the corresponding hodogram of
the rotating tangential magnetic field in the region of strong rotating field. Bottom panel: the tangential magnetic-field component $B_y$ as a function of time relative
to the STEREO-A shock crossing. The green vertical lines indicate the eleven
selected points marking ten complete magnetic-field rotations within the shock
transition. The time intervals between consecutive selected points represent
the measured durations of the rotations. The shaded region indicates the
selected shock-transition interval.
}
\label{fig:stereo}
\end{figure*}

The interplanetary shock was observed by STEREO-A on
2007 October 18 at 16:46:12 UT.
Magnetic-field measurements were obtained from the
In-situ Measurements of Particles and CME Transients (IMPACT) suite,
including the magnetometer (MAG) \citep{Luhmann2008IMPACT,Acuna2008StereoMAG},
while proton plasma measurements were obtained from the
PLAsma and SupraThermal Ion Composition (PLASTIC) investigation
\citep{Galvin2008PLASTIC}.
At the time of the shock crossing, STEREO-A was in a heliocentric orbit
near $1$ AU, ahead of Earth in its orbit.
For this shock crossing, the magnetic-field measurements have a sampling
rate of $8$ samples per second.
Vector quantities are given in the inertial radial--tangential--normal
(RTN) coordinates.
The upstream and downstream intervals for calculating the mean upstream
and downstream magnetic fields were chosen visually as
$-399.5$ to $-200.6$ s and $289.2$ to $396.0$ s relative to the shock crossing,
respectively.

Within the selected shock-transition interval, ten complete magnetic-field rotations are identified between eleven selected points, as shown in the bottom panel of Figure~\ref{fig:stereo}. The transition interval extends from approximately \(1.5\) s to \(25.9\) s relative to the shock crossing, with a total duration of approximately \(24.4\) s.

The mean rotation duration is approximately
$2.4$ s,
corresponding to a mean spatial separation of
$172$ km, or $2.07\,d_i$, or \(\approx 0.8 r_u\).
The full selected transition width is approximately
$1722$ km, or $20.71\,d_i$.

\subsection{THEMIS-B 2016-03-11 05:25:41 event}

\begin{figure*}[t]
\centering
\includegraphics[width=\textwidth]{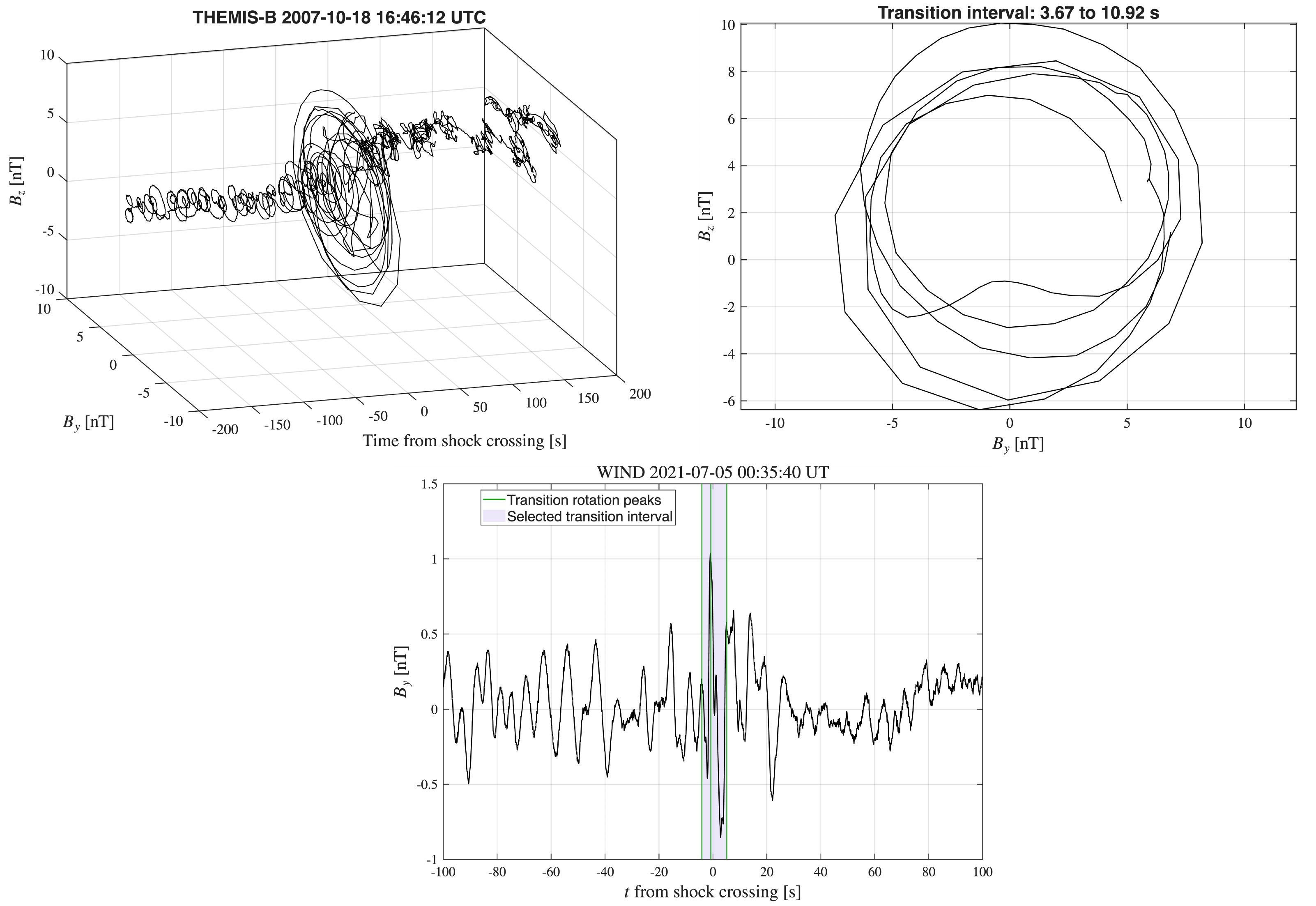}
\caption{
THEMIS-B observation of the 2016 March 11 interplanetary shock.
Top left panel: the evolution of the tangential magnetic field through the shock
transition in the shock coordinates (see text). The magnetic field rotation
is visible across the transition. Top right panel: the corresponding hodogram of
the rotating tangential magnetic field in the region of strong rotating field. Bottom panel: the tangential magnetic-field component $B_y$ as a function of time relative
to the THEMIS-B shock crossing. The green vertical lines indicate the six
selected points marking five complete magnetic-field rotations within the
shock transition. The time intervals between consecutive selected points
represent the measured durations of the rotations. The shaded region indicates
the selected shock-transition interval.
}
\label{fig:themis}
\end{figure*}

The interplanetary shock was observed by the
Time History of Events and Macro-scale Interactions during Substorms (THEMIS)
mission, spacecraft B, on 2016 March 11 at 05:25:41 UT.
Magnetic-field measurements were obtained from the
Fluxgate Magnetometer (FGM) \citep{Auster2008THEMISFGM}, while proton plasma
measurements were obtained from the Electrostatic Analyzer (ESA)
\citep{McFadden2008THEMISESA}.
At the time of the shock crossing, THEMIS-B, operating as ARTEMIS-P1,
was in lunar orbit.
For this shock crossing, the magnetic-field measurements have a sampling
rate of $16$ samples per second.
Vector quantities are given in the native
Geocentric Solar Ecliptic (GSE) coordinates.
The upstream and downstream intervals for calculating the mean upstream
and downstream magnetic fields were chosen visually as
$-46.3$ to $-3.0$ s and $16.5$ to $57.1$ s relative to the shock crossing,
respectively.

Within the selected shock-transition interval, five complete magnetic-field rotations are identified between six selected points, as shown in Figure~\ref{fig:themis}. The individual rotations and the corresponding \(B_y(t)\) peak-to-peak intervals are shown in the bottom panel. The mean duration of one rotation is \(1.5\) s, corresponding to a spatial scale of approximately \(1.74\,d_i=0.9\,r_u\).

\section{Theoretical Model}

The objective of the present work is not to construct a complete kinetic description of quasi-parallel collisionless shocks. Instead, we seek to develop a simplified analytical framework capable of describing one of the most striking observational features of quasi-parallel shocks: the coherent rotation of the magnetic field within the shock transition region.
Some observations have demonstrated that the magnetic field inside the shock ramp does not evolve monotonically from the upstream to the downstream state. Instead, the transverse magnetic field undergoes nearly circular rotations whose amplitude gradually increases while approaching the shock ramp. Although this magnetic structure has now been identified in several individual spacecraft observations, the physical mechanism responsible for its formation, as well as the process responsible for the gradual decay of these rotations downstream of the shock, remain incompletely understood.
The purpose of the present model is therefore intentionally modest. We aim to reproduce the large-scale evolution of the rotating magnetic field throughout the shock transition. In particular, the model describes how weak upstream oscillations may evolve continuously into the large-amplitude rotations observed inside the magnetic ramp.

\begin{figure*}[t]
    \centering
      \includegraphics[width=\textwidth]{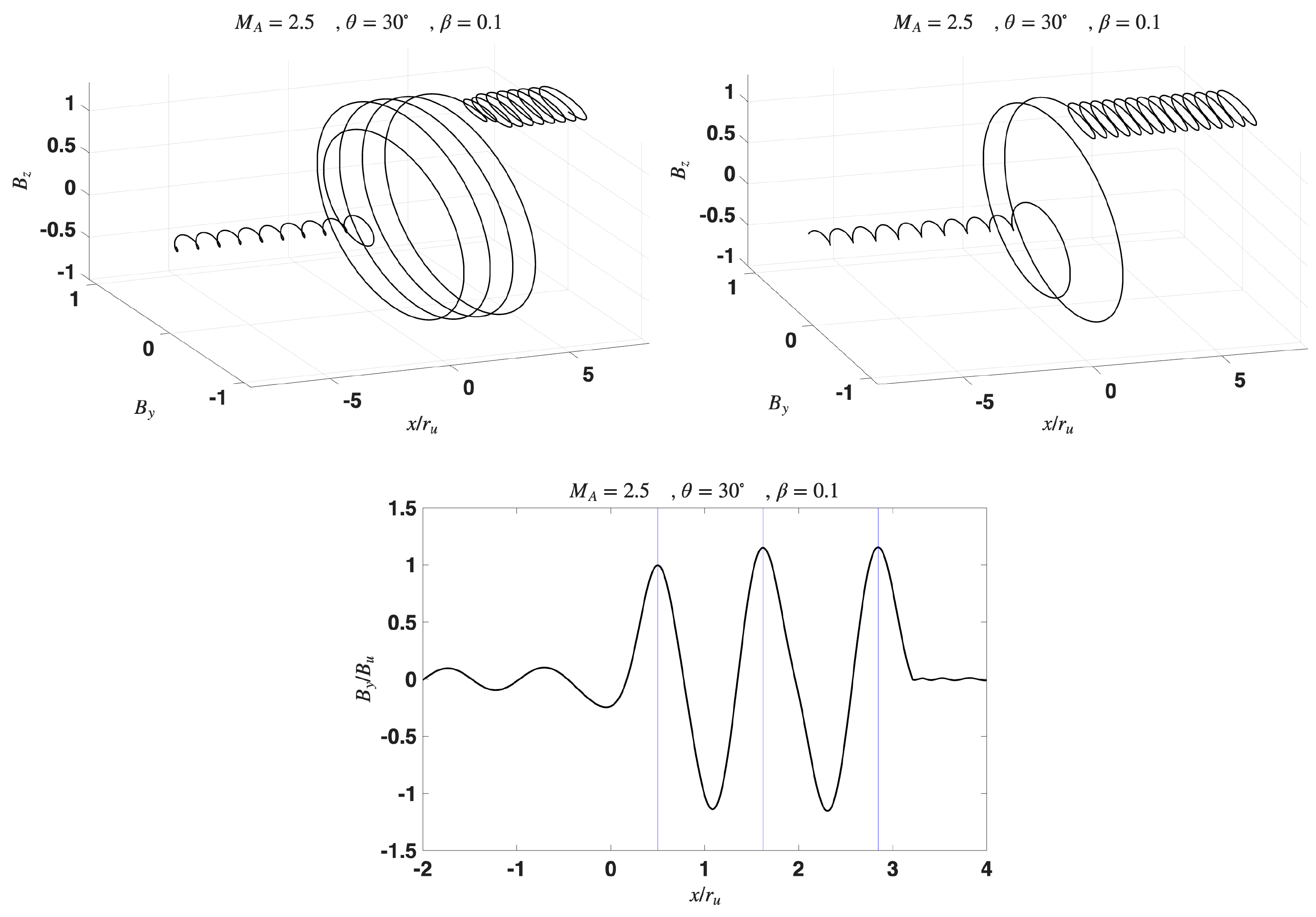}
    \caption{
    Top left: the tangential magnetic field for the model, described in the text, with $L=7$ and $x_c=30$. Top right: $L=3$ and $x_c=10$. Bottom: \(B_y\) for $L=5$ and $x_c=25$. In all cases $M_A=2.5$, $\theta=30^\circ$,
$\beta=0.1$,
    $\epsilon=0.65$,
  and  $D=2.5$.   }
    \label{fig:model_cases}
\end{figure*}

At present, the microscopic physical mechanisms responsible for limiting the amplitude of these rotations and for their subsequent damping in the downstream region remain uncertain. Possible candidates include wave--particle interactions, nonlinear turbulence, kinetic instabilities, and dissipative processes beyond the validity of a two-fluid description. These processes are not explicitly included in the present work.
Instead, the emphasis is placed on understanding how the observable magnetic structure depends upon a small number of macroscopic upstream parameters. By systematically varying these parameters, the model provides a framework for investigating the conditions under which large magnetic rotations develop inside quasi-parallel shocks.
Although the number of parameters may look large, qualitatively all profiles exhibit small rotation of \(\bm{B}_\perp\) upstream, large rotation in the transition region, and again small rotation downstream. Figure~\ref{fig:model_cases} shows the rotation for the following set of parameters:
\(\theta_{Bn}=30^\circ\), \(M=2.5\), \(\beta_u=0.1\), \(\epsilon_0=0.65\), \(D=2.5\), \(L=7\), and \(N_0=0.9N_d\).  The parameters \(\epsilon_0\) and \(D\) determine the sharpness of the transition from the downstream to the upstream and the upstream amplitude. The number of rotations is determined by the parameter \(x_c\): the farther from the transition, the more oscillations are seen.  The peak-to-peak distance in the plot \(B_y(x)\) is \(\approx 1.2 r_u\).

 The model is not particularly sensitive to the shock angle $\theta_{Bn}$, the Alfvénic Mach number $M$, the plasma beta $\beta$. The upstream wave amplitude is sensitive to the dissipation strength \(\epsilon\) and the width of the localized dissipation region.   

The underlying hypothesis is that the magnetic rotations constitute a generic property of quasi-parallel collisionless shocks throughout the heliosphere, and that their observable characteristics can be organized through a relatively small set of macroscopic control parameters. The present model therefore serves as a framework for interpreting spacecraft observations obtained at different planetary bow shocks and interplanetary shocks using a common physical description.

\section{Discussion}

The estimated spatial scales of a single rotation and the total transition region are summarized in Table~\ref{table:rotations}. \begin{table*}[htb]
\centering
\caption{Temporal and spatial properties of the magnetic rotations across the shock transition}
\label{table:rotations}
\begin{tabular}{l c c c c c c c c}
\toprule
Mission &
\(N_{rot}\) &
\(T_{rot}\) &
\(V_{sh}\) &
\(L_{tr}\) &
\(d_i\) &
\(r_u\) &
\(L_{rot}/d_i\) &
\(L_{rot}/r_u\)
\\
&
&
s &
km/s &
km &
km &
km &
&
\\
\midrule
PSP &
1 &
2.84 &
420.6 &
381.0 &
66.23 &
268.02 &
5.75 &
1.42
\\
SOLO &
2 &
1.00 &
623.0 &
657.1 &
34.85 &
97.41 &
9.43 &
3.37
\\
Wind &
2 &
5.93 &
351.8 &
696.9 &
107.24 &
297.59 &
3.25 &
1.17
\\
STEREO-A &
10 &
2.44 &
331.3 &
1722.4 &
83.17 &
217.07 &
2.07 &
0.79
\\
THEMIS-B &
5 &
1.45 &
352.2 &
451.2 &
51.94 &
104.60 &
1.74 &
0.86
\\
\bottomrule
\end{tabular}
\vspace{0.5em}
\begin{minipage}{\textwidth}
\footnotesize
\(N_{rot}\) is the number of complete magnetic-field rotations
identified within the selected shock-transition interval, and
\(L_{tr}\) is the full spatial width of that interval.
\end{minipage}
\end{table*}
Despite the diversity of environments and plasma conditions, the shock transition exhibits a remarkably similar behavior in all cases. In particular, the magnetic field evolution across the shock is not consistent with purely random or turbulent fluctuations. Instead, a clear rotational structure is observed: the magnetic field vector traces organized, often circular or spiral-like trajectories during the transition. These rotations are coherent. Importantly, this behavior is independent of the large-scale nature of the shock. This suggests that the observed rotational patterns are an intrinsic property of the shock transition itself.
These results indicate that the shock transition is a dynamically organized region, where magnetic field evolution is governed by coherent rotational processes rather than fully developed turbulence.
In addition to the coherent rotational structure observed throughout the sample, the quantitative analysis suggests that the shock transition may be organized in terms of a characteristic magnetic-rotation scale. For four of the five events, the mean spatial scale of an individual rotation is  within \(0.8-1.4\ r_u\),  in agreement with the proposed model.

The total width of the rotational transition is not determined solely by the size of an individual rotation. In particular, STEREO-A and THEMIS-B exhibit comparable characteristic rotation scales, while the STEREO-A transition contains a larger number of complete rotations. The broader transition in STEREO-A therefore results primarily from the larger number of rotations contained within it rather than from a substantially larger scale for each individual rotation. This indicates that the characteristic scale of a single rotation and the total spatial extent of the transition should be regarded as distinct physical quantities.

The transverse magnetic-field hodogram half-span is also systematically enhanced within the transition relative to both the upstream and downstream regions. This indicates that the shock transition is not only the region in which the rotations are observed, but also the region in which the transverse magnetic structure reaches its largest amplitude.

Solar Orbiter represents a notable exception to the characteristic few-\(d_i\) rotation scale found in the other events, with a mean rotation scale of approximately \(9.4\,d_i\). This may indicate that the characteristic rotational scale is not universal and can depend on the shock parameters, geometry, or local plasma conditions.

Finally, the maximum magnetic-field amplitude reached within the shock transition is not arbitrary. The Rankine--Hugoniot momentum-flux conservation relation constrains the maximum magnetic pressure that can be produced from the available upstream momentum flux, and therefore provides an upper bound on the magnetic-field amplitude attainable within the transition. In contrast, the conservation relations alone do not impose a non-zero minimum amplitude for the rotational structure; such a lower limit, if present, would have to arise from the specific kinetic or dispersive mechanism responsible for the rotations.

Taken together, these results suggest that the shock transition may be described as a finite sequence of magnetic rotations whose individual spatial scales are often of order several ion inertial lengths, while the total transition width is controlled primarily by the number of such rotations present. The amplitudes of these structures are further constrained by the finite upstream momentum flux available for conversion into magnetic pressure.

Although we do not yet know much about the half span of the rotation in the transition and yet cannot establish a lower limit on the amplitude of the
magnetic-field enhancement within the shock transition, its maximum amplitude can be constrained using the Rankine--Hugoniot conservation relations.

For a one-dimensional shock, conservation of the normal momentum
flux gives
\begin{equation}
\rho_u V_{u,n}^{2}
+
P_u
+
\frac{B_{t,u}^{2}}{2\mu_0}
=
\rho V_n^{2}
+
P
+
\frac{B_t^{2}}{2\mu_0},
\end{equation}
where $V_n$, $P$, and $B_t$ are the normal plasma velocity,
thermal pressure, and tangential magnetic field, respectively.
The quantities on the right-hand side are evaluated within
the shock transition.

The theoretical maximum is obtained in the limiting case in which
the kinetic and thermal-pressure contributions within the transition
are minimized, allowing the largest possible fraction of the
available momentum flux to be converted into magnetic pressure.
Consequently,
\begin{equation}
\frac{B_{t,\max}^{2}}{2\mu_0}
\leq
\rho_u V_{u,n}^{2}
+
P_u
+
\frac{B_{t,u}^{2}}{2\mu_0}.
\end{equation}
Rearranging yields
\begin{equation}
B_{t,\max}
\leq
\left[
B_{t,u}^{2}
+
2\mu_0
\left(
\rho_u V_{u,n}^{2}
+
P_u
\right)
\right]^{1/2}.
\end{equation}

Therefore, although the amplitude of the magnetic-field
enhancement may be arbitrarily small, its maximum value is
bounded by the available upstream momentum flux.
The observed magnetic overshoot may exceed the asymptotic
downstream magnetic field, but it remains subject to this
upper bound.

The model is phenomenological. At this stage, we do not know what causes the localized dissipation and do not have an estimate of the dissipative coefficient from first principles. The polytropic equation of state should, in principle, be replaced within the shock with an equation of state which better takes into account the changes in the ion distribution across the shock front. Yet, the model catches the main features: the sharp transition to the large rotation of the magnetic field,  the relaxation of this rotation farther downstream, and the different number of rotations in the transition region for different shocks. The model performs well for quasi-parallel shocks since there are no or almost no reflected-transmitted ions, which makes the polytropic equation of state a satisfactory approximation. The model is not expected to perform equally well in quasi-perpendicular shocks, where the contribution of the reflected-transmitted ions in the downstream distribution is non-negligible


\section{Two-Fluid Shock Model}

{ The one-dimensional stationary two-fluid plasma model has been successful in describing the magnetic field in the upstream region~\citep{Gedalin1998Low-frequency-n,Gedalin2015Profile-of-a-lo,Balikhin2023Structure-of-a-}. The basic equations in the massless electron quasi-neutral resistive limit read~\citep{Gedalin2015Profile-of-a-lo}:
\begin{align}
&nm_iv_x\frac{d}{dx} \bm{v}_i=-\hat{x}\frac{dp_i}{dx} + ne(\bm{E}+\bm{v}_i\times\bm{B})  - n\nu(\bm{v}_i-\bm{v}_e)\\
&0=-\hat{x}\frac{dp_e}{dx} - ne(\bm{E}+\bm{v}_e\times\bm{B})  - n\nu(\bm{v}_e-\bm{v}_i)
\end{align}
The dissipation, described by the friction \(\nu\), conserves momentum but does not conserve energy.  Using the normalization
\begin{align}
&\bm{b}=\frac{\bm{B}_\perp}{B_u\sin\theta_{Bn}}, \quad N=\frac{n}{n_u}
\end{align}
the equations can be written in the following dimensionless universal form
\begin{align}
&\frac{db_y}{dx}-\epsilon\frac{db_z}{dx}=
N(1-s)-(1-Ns)b_z
\\
&\frac{db_z}{dx}+\epsilon\frac{db_y}{dx}
=
(1-Ns)b_y\\
&\frac{1}{N}+rb^2+tf(N)=1+r+t\label{eq:pbalance}
\end{align}
where the subscript \(u\) refers to the upstream region, \(\theta_{Bn}\) is the angle between the shock normal and the upstream magnetic field, \(\bm{B}_\perp \perp \hat{x}\), and 
\begin{align}
&s=\frac{\cos^2\theta_{Bn}}{M_A^2}, \quad r=\frac{\sin^2\theta_{Bn}}{2M_A^2},  \quad t=\frac{\beta}{2M_A^2}, \quad p=p_e+p_i, \quad f(N)=\frac{p(N)}{p_u}
\end{align}
The polytropic pressure, \(p=p_u(n/n_u)^\gamma\),  \(\gamma=5/3\),  which is \(f(N)=N^\gamma\) in the normalized form. The coordinate is normalized with the whistler length \(l_w\).
The dissipation parameter is 
\begin{align}
&\epsilon=\frac{l_d}{l_w}, \quad l_d=\frac{c^2\nu}{4\pi n_u e^2V_u}
\end{align}
Here we modify two key ingredients of the model, making them coordinate-dependent.  The dissipation (effective resistivity) is assumed to occur within a narrow transition from upstream to downstream, due to anomalous resistivity produced by instabilities caused by currents in this region~\citep{Sagdeev1966Cooperative-Phe}. Accordingly, \(\epsilon\) is now a function 
\begin{align}
&\epsilon(x)=\epsilon_0\cosh^{-2}\frac{x}{D}
\end{align} 
localized in the vicinity of the shock transition, \(|x|\lesssim D\). Using Rankine-Hugoniot relations~\citep[see, e.g.][and references therein]{Kennel1985A-quarter-centu}, we determine the downstream parameters \(N_d\), \(B_d\),  and \(p_d\). Note that the standard Rankine-Hugoniot relations are only approximately valid because of the non-conservation of energy. This non-conservation is weak, though, since the dissipation occurs in a thin layer. The polytropic equation of state is adapted to continuously change the pressure from \(p_u\) to \(p_d\), reflecting the non-adiabatic ion heating during the shock crossing. This is done by replacing \(p=p_u(n/n_u)^\gamma\) with \(p=p_0(x)(n/n_u)^\gamma\). In the normalized form, this corresponds to the replacement of the constant \(t\) with a function 
\begin{align}
&t(x)=t_u+\frac{1}{2}\left(t_d-t_u\right)\left(\tanh \frac{x-x_c}{L}+1\right)
\end{align}
gradually increasing from \(t_u\) for \(x\lesssim x_c-L\) to \(t_d=p_d/n_d^\gamma\) for \(x\gtrsim x_c+L\).    

The equations of the model cannot be solved analytically. We solve them numerically, starting at some \(N_0\), \(b_y=0\), and \(b_z\) derived from \eqref{eq:pbalance} in the downstream region, where \(t=t_d\), and proceeding toward upstream using the 4th order Runge-Kutta solver.


\section*{Open Research and Data Availability}

All shock events analyzed in this work are derived from publicly available datasets and mission archives.
Interplanetary shock catalogs were obtained from multiple sources, including the SHARP database \cite{sharp_database}, the SERPENTINE shock catalog \cite{serpentine_multispacecraft,serpentine_solo_catalog}, and the Solar Orbiter interplanetary shock list available via Zenodo \cite{solo_irfu_shock_list}. 
Additional shock parameters were obtained or verified using the CfA interplanetary shock database \cite{cfa_shock_database}, and previously compiled shock catalogs such as those by Jian et al. \cite{jian_stereo_shocks}. 
THEMIS event identification and data access were performed using the THEMIS data system \cite{themis_event_database}, and we additionally cite the THEMIS mission description paper \cite{angelopoulos2008} to properly acknowledge the mission framework.
Mission data were accessed through publicly available archives, including Parker Solar Probe, Solar Orbiter, Wind, STEREO, and THEMIS.
For selected events, parameters such as the shock angle, Mach number, and plasma beta were derived directly from the data when not consistently reported across catalogs.
Specific sources for each event are indicated in Table~\ref{table:params}.

\appendix


\section{Observational Methods}

\subsection*{Spacecraft data and event-specific analysis intervals}
For each shock, upstream and downstream intervals are selected manually from the magnetic-field and plasma observations. These intervals are chosen sufficiently far from the transition to provide representative upstream and downstream states while avoiding the strongly varying magnetic structure within the shock transition itself. The mean upstream and downstream magnetic fields, proton densities, proton bulk velocities, and proton temperatures are then calculated over the selected intervals.

\subsection*{Shock-normal determination and shock coordinates}
The magnetic-field and plasma measurements are initially analyzed in the coordinate system appropriate to each spacecraft data set (e.g., RTN for the heliospheric missions and GSE for THEMIS). The measured magnetic-field and plasma quantities are then transformed into a common shock-aligned coordinate system defined by the shock normal and two mutually perpendicular tangential directions. Although the shock surface need not be strictly planar over larger spatial scales, the analysis uses the locally determined shock normal at each crossing. Such departures from global planarity do not affect the identification of the magnetic rotations considered here, which is based on the observed evolution of the tangential magnetic-field components through the shock transition.

Several standard coplanarity methods are used for the shock coordinates for each event as a
consistency check. In these coordinates \(\hb{n}=\hb{x}\) is along the shock normal pointing toward downstream, \(\hb{y}\) is the noncoplarity direction, and \(\hb{z}=\hb{x}\times\hb{y}\). The unit vectors are constructed in such a way that \(B_{uz}>0\). Here and hereafter, \(u\) and \(d\) denote upstream and downstream, respectively. Let
\begin{align}
&\Delta \bm{B}=\bm{B}_d-\bm{B}_u, \qquad \Delta \bm{V}=\bm{V}_2-\bm{V}_1
\end{align}
where \(\bm{B}_u\) and \(\bm{B}_d\) are the upstream and downstream magnetic fields (same in the spacecraft frame and in the shock frame), and \(\bm{V}_1\) and \(\bm{V}_2\) are the upstream and downstream velocity vectors in the spacecraft frame. Then the mixed coplanarity MX3~\citep{Schwartz1998Shock-and-Disco} gives
\begin{align}
&\hb{z}=\frac{\Delta \bm{B}}{|\Delta \bm{B}|}, \qquad \hb{y}=\frac{\Delta \bm{V}\times \Delta \bm{B}}{|\Delta \bm{V}\times \Delta \bm{B}|}, \qquad \hb{x}=\hb{y}\times\hb{z}
\end{align}
Mixed-coplanarity methods are commonly used for collisionless-shock normal determination~\citep{Schwartz1998Shock-and-Disco,Gedalin2021Shock-Mach-Numb}.  The  tangential magnetic field components are \(B_y\) and \(B_z\). 

The shock angle is calculated directly from the upstream magnetic field and the adopted shock normal,
\begin{equation}
\theta_{Bn}
=
\cos^{-1}
\left(
\frac{
\left|
\mathbf{B}_u\cdot\hb{x}
\right|
}{
|\mathbf{B}_u|
}
\right).
\end{equation}

\subsection*{Shock speed and characteristic plasma scales}
Let the proton densities in the upstream and downstream uniform regions be \(n_u\) and \(n_d\), and the corresponding ion velocities in the shock frame be \(\bm{V}_{u}\) and \(\bm{V}_{d}\). The particle number conservation reads
\begin{align}
&n_u\bm{V}_u\cdot\hb{x}=n_d\bm{V}_d\cdot\hb{x}
\end{align}
where 
\begin{align}
&\bm{V}_u=\bm{V}_1-V_{sh}\hb{x}, \qquad \bm{V}_d=\bm{V}_2-V_{sh}\hb{x}
\end{align}
With all this
\begin{align}
&V_{sh}=\frac{(n_d\bm{V}_2-n_u\bm{V}_1)\cdot\hb{x}}{n_d-n_u}\\
&V_u\equiv\bm{V}_u\cdot\hb{x}=\frac{(\bm{V}_1-\bm{V}_2)\cdot\hb{x}}{1-n_u/n_d}
\end{align}

The measured temporal intervals are converted into
spatial scales using the upstream normal plasma
speed in the shock-rest frame, under the assumption
that the magnetic structures are convected with
the upstream flow.

The upstream Alfv\'en speed, calculated from the upstream magnetic-field magnitude and proton density, and the corresponding Alfv\'enic Mach number are
\begin{align}
&V_A=\frac{B_u}{\sqrt{\mu_0n_um_p}}, \qquad M_A=\frac{V_u}{V_A}
\end{align}

The upstream proton beta is calculated from the proton thermal pressure and magnetic pressure,
\begin{equation}
\beta_i
=
\frac{
n_u k_B T_{i,u}
}{
B_u^2/(2\mu_0)
}.
\end{equation}
The upstream ion inertial length is 
\begin{align}
&d_i=\frac{c}{\omega_{pi}}, \qquad \omega_{pi}=\sqrt{\frac{n_ue^2}{\varepsilon_0 m_p}}
\end{align}

{
Two additional upstream characteristic length scales are used for comparison.
The characteristic whistler length is defined as
\begin{equation}
l_w
=
\frac{\cos\theta_{Bn}}{M_A}d_i,
\end{equation}
and the upstream ion gyro-radius scale is
\begin{equation}
r_u
=\frac{V_u}{\Omega_i}=
M_A d_i, \qquad \Omega_i=\frac{eB_u}{m_p}
\end{equation}
}

\subsection*{Identification of magnetic-field rotations}
 Equivalent peak points on successive rotations are selected manually from this representation. The first and last selected phase points define the boundaries of the rotational transition region, while adjacent markers define individual complete rotations.

The magnetic-field rotations within the shock-transition region are identified directly from the evolution of the tangential magnetic-field components. Consecutive selected peak-to-peak points define individual complete rotations
To compare the observed rotation scales between different shocks, the mean rotation scale is normalized by the upstream ion inertial length and by the characteristic upstream length scale defined above,
\begin{equation}
\frac{\left\langle L_{\rm rot}\right\rangle}{d_i},
\qquad
\frac{\left\langle L_{\rm rot}\right\rangle}{r_u}.
\end{equation}
These quantities, together with $N_{\rm rot}$, the mean temporal interval between consecutive selected points, $V_{\rm sh}$, $L_{\rm tr}$, $d_i$, $l_w$, and $r_u$, are summarized in Table~\ref{table:rotations}. We also examined the upstream magnetic field in order to determine whether a characteristic peak-to-peak separation could be identified and compared with the structures observed within the shock transition. In most events, however, the upstream magnetic field contains irregular and overlapping structures with no unique peak-to-peak separation that can be selected reliably. For this reason, no characteristic upstream interval is used in the quantitative comparison, and the analysis is restricted to structures measured directly within the shock-transition region. The transverse magnetic-field excursion is additionally characterized from the $B_y$--$B_z$ hodogram. For each event, two opposite extreme points of the hodogram are selected, corresponding to the maximum span of the observed rotation. The magnetic half-span, $R_B$, is then defined as half of the distance between these two points in the $B_y$--$B_z$ plane. Thus, $R_B$ provides a simple measure of the characteristic amplitude of the magnetic-field rotation and has units of magnetic field. For comparison between shocks with different upstream magnetic-field strengths, we use the normalized half-span
\begin{equation}
\widetilde{R}_B=\frac{R_B}{B_u}.
\end{equation}

\section{Parameters of the observed shocks} 

\begin{table*}[t]
\centering
\caption{Parameters of the IP shocks}
\label{table:params}
\begin{tabular}{|p{2.5cm} |p{2.5cm}| p{2.5cm}| p{2.5cm}| p{2.5cm}|p{2.5cm}|}
\toprule
 & PSP 
2021-06-30 14:58:19 UTC &  SOLO 
2022-03-11 19:52:39 UTC & Wind  
2021-07-05 00:35:40 UTC & STEREO  
2007-10-18 16:46:12 UTC & THEMIS    
2016-03-11 05:25:45 UTC \\
\toprule
Source  & ~\citep{psp_shock_catalog,Kilpua2023}& \citep{solo_irfu_shock_list,serpentine_solo_catalog}&~\citep{serpentine_multispacecraft} &~\citep{jian_stereo_shocks,Blanco-Cano2016Interplanetary-} &~\citep{angelopoulos2008,themis_event_database}\\
\toprule
\midrule
Coordinates & RTN & RTN & RTN & RTN & GSE\\
\(\bm{B}_u\), nT &[4.6,-1.5,2.0]&[-28.9,18.0,9.3] & [1.8,0.8,0.7]& [-3.0,1.2,-1.1]& [5.9,-1.5,1.5]\\
\(\bm{B}_d\), nT &[5.5,-7.0,5.7] &[-34.9,28.7,-63.2] & [2.1,1.8,1.1]&[-3.5,3.8,-1.7] &[6.4,-0.8,3.9] \\
\(|\bm{B}_u|\), nT &5.2 &35.3 &2.1 & 3.4& 6.2\\
\(|\bm{B}_d|\), nT &10.6 &77.7 & 3.0&5.4 & 7.5\\
Normal, \(\hat{\mathbf{n}}\) &[0.978, 0.016, -0.207] &[-0.834, 0.532, 0.147] &[0.941, -0.330, 0.079] &[0.869,0.264,0.418] & \\
Upstream velocity, km/s & [293,24,0]&[364,16,3] & [310,-5,-5]&[298,2,2] & [-296,15,-1]\\
Downstream velocity, km/s  &[372,19,-12] &[583,-31,-61] & [332,-14,-3]&[320,22,12] & [-325,19,4]\\
\(n_u\), cm\(^{-3}\) & 12&42.8& 4.52&7.52 &19.27 \\
\(n_d\), cm\(^{-3}\)  &30 &125.5 & 7.63& 12.60& 36.27\\
Shock speed, \(V_{sh}\), km/s &420 &623 & 352& 331& 352\\
\(M_A\) & 4.0 &2.8 & 2.8&2.6 &2.0 \\
\(\theta_{Bn}\) &40\(^\circ\) & \(7^{\circ}\)&\(46^{\circ}\) & \(36^{\circ}\)& \(25^{\circ}\) \\
\(d_i\), km & 66&35 & 107&83 &52 \\
& & & & & \\
\bottomrule
\end{tabular}
\end{table*}
\bibliographystyle{aasjournalv7.1}
\bibliography{sample701N}

\end{document}